\documentclass[10pt,letterpaper]{article}
\input{glyphtounicode}
\usepackage[hmargin=0.85in,vmargin=0.75in]{geometry}
\usepackage{amsmath,array,booktabs,float,graphicx,microtype,tabularx}
\usepackage[hidelinks]{hyperref}
\graphicspath{{figures/}}
\hypersetup{
  pdftitle={What a Collective Trace Can Establish: An audit of gradient provenance and NCCL progress on GB300 MNNVL},
  pdfauthor={Zixin Jia, Chengzhu Zhang},
  pdfsubject={Provisional workshop manuscript}
}
\title{What a Collective Trace Can Establish: An audit of gradient provenance and NCCL progress on GB300 MNNVL}
\author{Zixin Jia\textsuperscript{1,*} \qquad Chengzhu Zhang\textsuperscript{2,*}\\[4pt]
  \small\textsuperscript{1}Peking University\\
  \small\textsuperscript{2}Central University of Finance and Economics\\[3pt]
  \small\textsuperscript{*}These authors contributed equally to this work.}
\date{\small Provisional manuscript}
\makeatletter
\renewcommand{\@maketitle}{%
  \begin{center}
    {\LARGE\@title\par}
    \vspace{0.8em}
    {\large\begin{tabular}{c}\@author\end{tabular}\par}
    \vspace{0.75em}
    \@date
  \end{center}
}
\makeatother

\begin{document}
\maketitle
\begin{abstract}
Across eight GB300 ranks and four measured all-reduces, collective sequences and payload sizes
agreed with the configured fusion map. The exported records did not identify the writer and
fusion-buffer slot for a selected gradient. They also left the division of channel activity
between waiting and progress unresolved. We report a reproducible event-generation join and two
byte assignments consistent with the same collective record. On CPU controls, the diagnostic
accepts a complete synthetic chain and detects superseded event generations and intervening
writes, conditional on supplied allocation lifetimes. In a separate four-rank synthetic replay,
split minimized aligned median latency, fused minimized aligned mean latency, and independently
shifting the ranks made fused win even under the median objective. Native hardware slowdown
remains unresolved.

\end{abstract}

\section{Introduction}
Two equal-length gradients can exchange fusion slots while every rank still reports the expected
all-reduce size. A timeline locates the consumer. Blaming one gradient for a delay requires
identifying its bytes and establishing that their readiness limited completion.

dPRO models global training dataflow~\cite{ref1}. Daydream derives scheduling dependencies from
low-level traces~\cite{ref2}. A replay edge determines eligibility; an executed operand
identifies the bytes read. We audit that distinction in one capture, exercise a CPU provenance
check on known inputs, and show how objective and rank alignment affect a synthetic fusion
decision.

\section{Setup and evidence requirements}
Dense TensorFlow/Horovod ResNet-50 used a frozen map: two groups of 107 variables fixed before
capture. The manifest records NVIDIA TensorFlow 2.17.0, Horovod 0.28.1, CUDA 12.8, NCCL 2.27.7
and Nsight Systems 2025.6.3. Four GB300 GPUs on each of two OS hosts formed one multi-node
NVLink (MNNVL) clique. NCCL reported one logical node. After 50 warmup steps, one placement
yielded two measured steps, four collective instances and 32 rank-level collective observations
across 16 rank-step windows.

The preserved launcher specified \texttt{--trace=cuda,nvtx,nccl} and \texttt{--nccl-trace=all},
with sampling and CPU context-switch tracing disabled~\cite{ref3}. The per-rank reports record
the v4 NCCL plugin with activation mask 71. The follow-up compared 2025.6.3 SQLite extracts with
2026.1.3 re-exports including JSON and blobs. Same-host nominal session epochs locate step
windows. Communicator and sequence identify corresponding calls across ranks.

\section{What the native trace exposes}
\textbf{Full-capture example before the measured steps.} On rank 1 the record and wait share
(globalPid, contextId, eventId, eventSyncId) = $(P,1,1,1)$, with process alias $P$. Their
streamId values are 16 and 17. On one thread, record API 1415 ended at 10.570895584 s and wait
API 1417 began at 10.570899808 s. The first measured window began at 67.783324908 s on the same
nominal axis. The wait row reports device 0. The process/context lookup gives device 1. Several
waits can observe one generation before the event is recorded again~\cite{ref4}. Across the full
eight-rank capture, 52,112 of 53,616 stream waits uniquely matched, and 1,504 had no match. All
47,808 event-record timestamps were zero. This dependency predates the measured window by 57.21
s. GPU completion time is unknown.

\clearpage
Group the measured all-reduce payloads by communicator, rank and sequence. Each rank recorded
sequences 99/100 in the first step and 101/102 in the second, carrying 90,494,880 then
11,839,488 bytes in both steps. Each rank-level collective had 32 distinct channel IDs.
Table~\ref{tab:native} locates the first missing evidence for each stronger inference.

\begin{table}[H]
\small
\caption{Native field audit. Event statistics cover the full capture. NCCL counts cover the two measured steps.}
\label{tab:native}
\begin{tabularx}{\linewidth}{@{}>{\raggedright\arraybackslash}p{0.23\linewidth} >{\raggedright\arraybackslash}X >{\raggedright\arraybackslash}X@{}}
\toprule
Recorded field & Supported inference & Missing evidence \\
\midrule
Kernel schema: launch correlation, stream & GPU kernel associated with its launch & Kernel schema lacks an output address \\
Full capture: event generation & 52,112 / 53,616 waits uniquely matched. & 47,808 / 47,808 event-record timestamps are zero. \\
Rank 1, full capture: copy size and kind & 7,404 copy activities recorded. & No paired source/destination offsets binding the tensor to its packed slot \\
Measured steps: rank, sequence, count & 4 logical instances, 32 rank-level observations. Payloads agree across ranks. & Exported collective payload lacks a send pointer. \\
Measured steps: channel endpoints & 1,024 Ring/LL channel records across 32 observations & No receive-ready, send-credit or consumption transition in the envelope \\
\bottomrule
\end{tabularx}
\end{table}

\begin{figure}[H]
\centering
\resizebox{0.88\linewidth}{!}{%
  \sffamily\small
  \begin{picture}(468,106)
    \put(3,98){\textbf{(a) Full capture, before the measured steps}}
    \put(18,75){\framebox(122,14){Event record, stream 16}}
    \put(140,82){\line(1,0){41}}
    \put(181,82){\makebox(106,0){same event generation}}
    \put(287,82){\line(1,0){46}}
    \put(333,75){\framebox(122,14){Stream wait, stream 17}}
    \put(3,63){Operands needed to follow one gradient}
    \put(18,28){\dashbox{3}(122,29){\shortstack{Writer output\\address missing}}}
    \multiput(146,42)(5,0){5}{\line(1,0){3}}
    \put(171,42){\vector(1,0){3}}
    \put(180,28){\dashbox{3}(132,29){\shortstack{Pack source and destination\\offsets missing}}}
    \multiput(318,42)(5,0){4}{\line(1,0){3}}
    \put(339,42){\vector(1,0){4}}
    \put(349,28){\dashbox{3}(106,29){\shortstack{NCCL send span\\operand missing}}}
    \put(3,14){Measured sequence 100, communicator $C$}
    \put(3,3){2,959,872 FP32 elements (11,839,488 bytes)}
    \put(286,12){\line(1,0){18}}
    \put(304,12){\line(2,1){16}}
    \put(304,12){\line(2,-1){16}}
    \put(320,14){\framebox(35,12){$A$}}
    \put(355,14){\framebox(35,12){$B$}}
    \put(390,14){\framebox(46,12){$\cdots$}}
    \put(320,0){\framebox(35,12){$B$}}
    \put(355,0){\framebox(35,12){$A$}}
    \put(390,0){\framebox(46,12){$\cdots$}}
  \end{picture}%
}

\smallskip
\noindent\makebox[\linewidth][l]{\sffamily\small\textbf{(b) Recorded channel envelope and hypothetical dependencies}}

\includegraphics[width=0.88\linewidth]{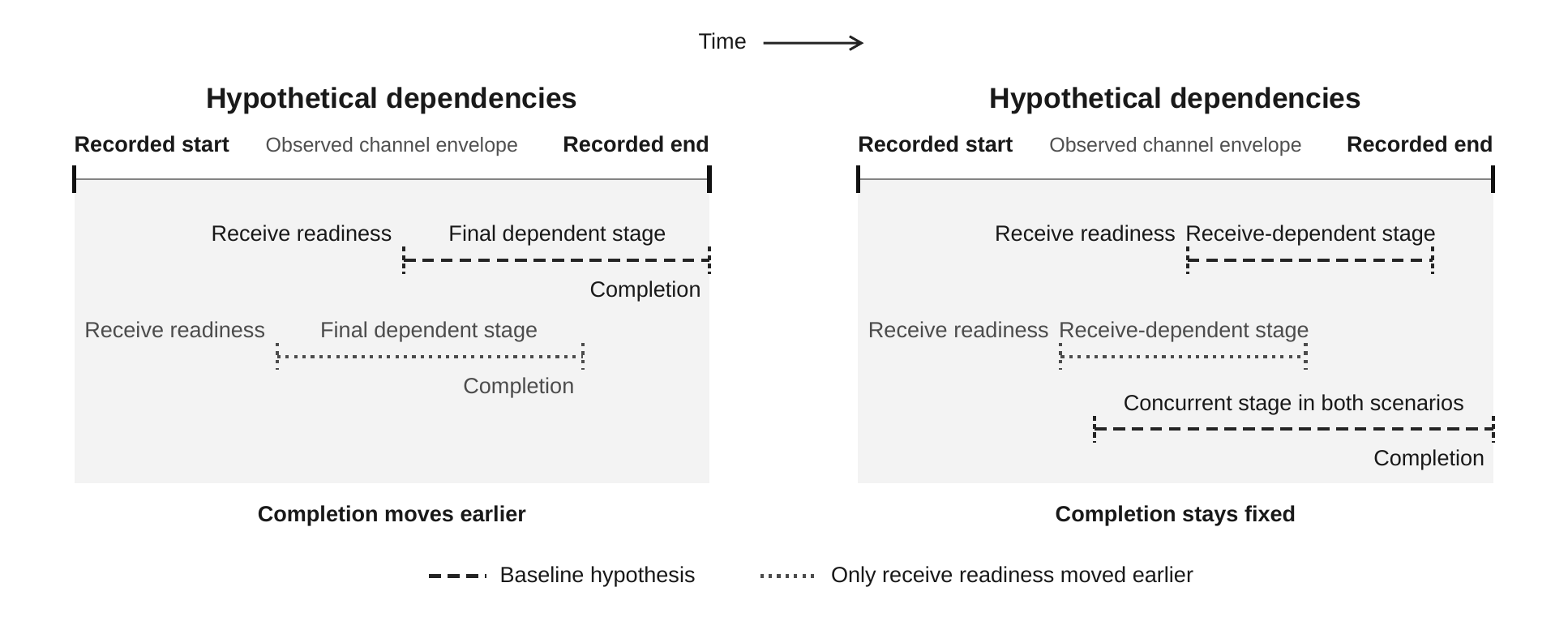}
\caption{(a) The solid event join orders work across streams. Dashed boxes mark unavailable operands.
Swapping equal-length $A$ and $B$ preserves the collective record.
(b) The trace records the channel's start and end. Advancing receive readiness moves completion
earlier in the left hypothesis. In the right hypothesis, the concurrent stage still finishes last.}
\label{fig:native}
\end{figure}

Figure~\ref{fig:native}(a) needs an executed pack tying A's live source to an offset to
distinguish the layouts. In panel (b), advancing receive readiness changes completion only in
the first case.

\textbf{Source inspection.} In pinned NCCL Ring/LL code, \texttt{readLL} polls receive FIFO
flags and \texttt{waitSend} checks send capacity~\cite{ref5}. An undeployed hook could witness
one local stall. To attribute completion, one must trace repeated stalls, relevant send waits
and competing cross-channel and cross-stage dependencies to the last finish. Hook perturbation
and wait durations were unmeasured.

\section{CPU validator and synthetic fusion replay}
\subsection{One-gradient validator controls}
The diagnostic tests a scoped, cross-stream witness for \texttt{predictions/bias:0}. On the
complete synthetic input, the final kernel write to $[4096,8096)$ in allocation generation 1
ends at 150 ns. Event 42, generation 7 orders the packing stream after that writer. Packing at
160--180 ns copies those bytes to offset 2,048 in the collective's send allocation (generation
2). The unique same-stream all-reduce covers the slot and ends at 230 ns.

\begin{figure}[H]
\centering
\includegraphics[width=0.94\linewidth]{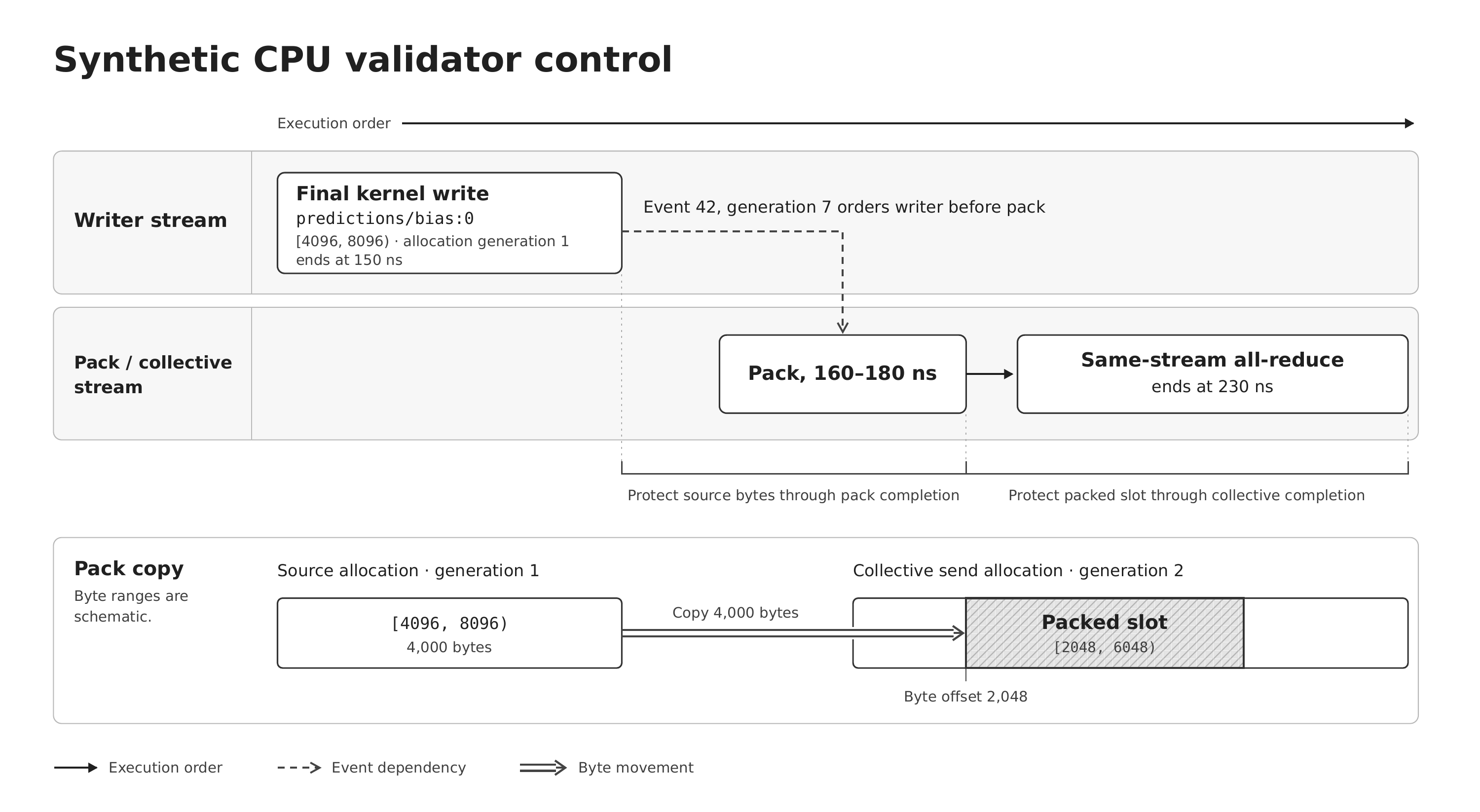}
\caption{Complete synthetic CPU validator control. The event generation orders the writer before packing.
The pack copies 4,000 bytes into the collective's send allocation at byte offset 2,048.}
\label{fig:validator}
\end{figure}

Figure~\ref{fig:validator} shows the ordering and byte ranges in this control.

Acceptance requires complete scoped writes and event records, truthful operands, canonical
storage identities, continuous allocation lifetimes and comparable timestamps. The checker tests
supplied records for conflicts. Independent allocation/free evidence is outside the witness
format. It protects the source through pack completion and the slot through collective
completion. It selects the pack by its source, destination inside the send span, stream and
order. A later snapshot to other storage leaves this link unique.

A wait uses the latest recorded state of its handle when the wait API is called~\cite{ref6}.
Re-recording handle 42 at 21--22 ns supersedes generation 7 before the 23--25 ns wait. Claiming
7 is inconsistent, and claiming 8 passes. Moving the re-record to 26--28 ns preserves 7.
Overlapping API intervals leave the order unresolved. Same-stream writer and pack without an
event remain outside the supported form.

The complete and five original negative controls retain their results. Full and partial
source-copy or destination-kernel overwrites contradict byte identity, while adjacent writes
pass. A different incarnation at the same live byte contradicts continuity. A distant address
poses no conflict. Missing operands or unsupported ordering leave provenance unestablished.
These outcomes concern the synthetic inputs alone.

\subsection{Typical-step latency and fixed-work time}
The separate synthetic fixture has four ranks and two gradients per rank. The first gradient is
ready at 19.50 or 24.90 ms and the second at 25.00 ms. Split schedules two serial 8.00 ms
collectives. The first waits for the latest first gradient, so split finishes at 35.50 ms if all
ranks are early and at 40.90 ms otherwise. Fused waits for the second gradient and takes 12.00
ms, always finishing at 37.00 ms.

\textbf{Objective.} Of 512 aligned steps, 288 were all early (56.25\%). Choosing fused incurs a
synthetic replay penalty of $100(37.00/35.50-1) \approx 4.23$\% on the aligned median. For fixed
work with additive step times, fused saves 441.60 modeled ms. Table~\ref{tab:replay} gives both
objectives.

\begin{table}[H]
\small
\centering
\caption{Synthetic completion times (ms). Means and medians summarize completed steps. Choosing
fused incurs a 4.23\% synthetic replay penalty relative to the aligned split median.}
\label{tab:replay}
\begin{tabular}{@{}llrrl@{}}
\toprule
Input & Objective or summary & Split & Fused & Lower \\
\midrule
512 aligned steps & Median & 35.50 & 37.00 & Split \\
512 aligned steps & Mean & 37.86 & 37.00 & Fused \\
Same 512 steps & Total & 19,385.60 & 18,944.00 & Fused \\
Mean inputs, 1 graph & Predicted completion & 37.86 & 37.00 & Fused \\
512 steps per shift & Within-trial median & 40.90 & 37.00 & Fused (200/200) \\
\bottomrule
\end{tabular}
\end{table}

\textbf{Mean inputs.} Ranks 0, 1, 2 and 3 each have the same mean readiness pair,
$(21.8625,25.00)$ ms. One dPRO graph evaluation therefore gives $\max(25,21.8625+8)+8 = 37.8625$
ms for split and $25+12 = 37.00$ ms for fused. The prediction equals the aligned mean on this
fixture.

\textbf{Alignment at fixed objective.} Each independent circular shift rotates the paired
gradient series of each rank within each segment. This preserves rank-local values and cyclic
order while changing which ranks arrive late together. Across 200 shifted trials, only 4--160 of
512 steps were all early (0.78--31.25\%). Every trial fell below half, moving the split median
to 40.90 ms. At exactly half, the conventional even-sample median would be 38.20 ms, still above
fused. These rotations demonstrate sensitivity to alignment within the fixture. Their count
provides no estimate of native prevalence. The mean-input row is a direct dPRO prediction. The
aligned and shifted distributions use the fixture adapter, cross-checked against the archived
replayer on all 16 early/late rank patterns.

\begin{figure}[H]
\centering
\includegraphics[width=0.78\linewidth]{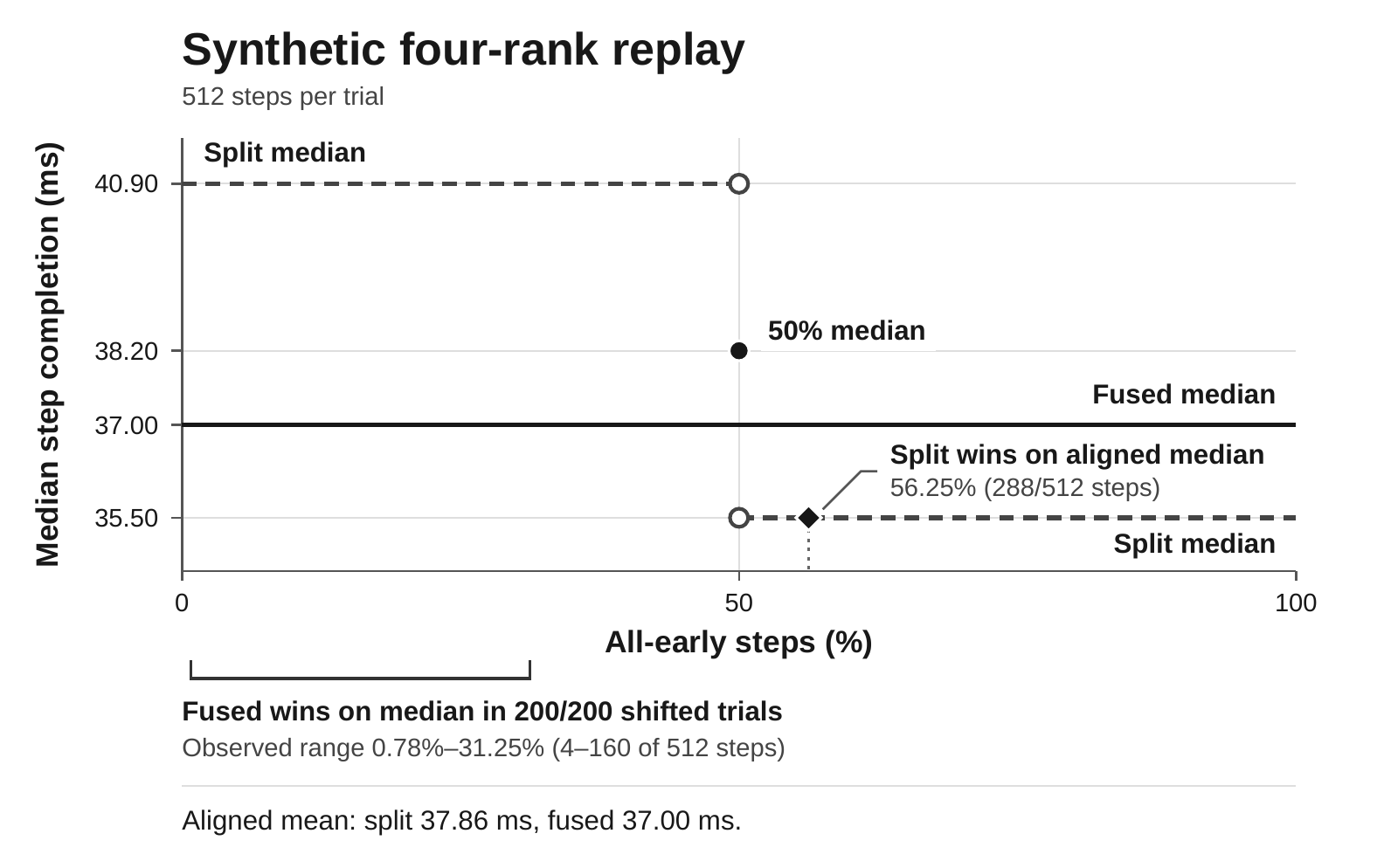}
\caption{Median step completion in the synthetic four-rank replay.
The aligned run lies above the 50\% all-early threshold, where split has the lower median.
All 200 shifted trials lie below the threshold, where fused has the lower median.}
\label{fig:replay}
\end{figure}

Figure~\ref{fig:replay} shows how the all-early fraction determines the median comparison in this fixture.

\clearpage
\section{Implications and limits}
For a gradient attribution, begin with the executed collective operand and work backward through
the last write to its packed subrange. Address reuse makes the allocation lifetime essential.
Event reuse makes the generation essential. The worked pair recovers the second identity while
the executed byte identity remains open. For completion attribution, establish which release
enabled the last dependent stage. Adding local waits can count concurrent work more than once.

\textbf{Verification artifact.} In the companion source bundle, \texttt{artifact/join.sql}
recovers the rank-1 pair. The per-rank counts come from \texttt{aggregate.sql}. Expected results
accompany the query. \texttt{native-\allowbreak extract.json} includes the two anonymized rows, expected
join, schema inventory and measured rank-step summaries. \texttt{check\_controls.py} exercises
the 21 CPU controls. \texttt{replay-counts.csv} gives counts for the aligned data and each
shifted trial. The build note identifies the retained inputs and verification commands.

This single placement, workload, map and collection configuration gives no estimate of
attribution frequency elsewhere. Independent validation of the $50\,\mu$s per-host clock bound,
profiler overhead and service time remained unverified. Calibration ended before either plan was
evaluated on held-out hardware runs. A native slowdown and its cause remain unresolved. In this
capture, matching collective byte counts and sequence numbers across every rank still leaves
open which gradient occupied a given slot.


\begin{thebibliography}{9}
\bibitem{ref1}
Hanpeng Hu, Chenyu Jiang, Yuchen Zhong, Yanghua Peng, Chuan Wu, Yibo Zhu, Haibin Lin, and Chuanxiong Guo.
dPRO: A generic performance diagnosis and optimization toolkit for expediting distributed DNN training.
In \emph{Proceedings of Machine Learning and Systems}, volume 4, 2022.
\href{https://proceedings.mlsys.org/paper_files/paper/2022/hash/b422680f3db0986ddd7f8f126baaf0fa-Abstract.html}{Proceedings record}.

\bibitem{ref2}
Hongyu Zhu, Amar Phanishayee, and Gennady Pekhimenko.
Daydream: Accurately estimating the efficacy of optimizations for DNN training.
In \emph{2020 USENIX Annual Technical Conference}, pages 337--352, 2020.
\href{https://www.usenix.org/conference/atc20/presentation/zhu-hongyu}{Proceedings record}.

\bibitem{ref3}
NVIDIA. Nsight Systems User Guide.
\href{https://docs.nvidia.com/nsight-systems/UserGuide/index.html#nvidia-nccl-trace}{NVIDIA NCCL trace}.

\bibitem{ref4}
NVIDIA. CUPTI 12.8: \texttt{CUpti\_ActivityCudaEvent2}.
\href{https://docs.nvidia.com/cupti/12.8/api/structCUpti__ActivityCudaEvent2.html}{Event record and synchronization ID}.

\bibitem{ref5}
NVIDIA. NCCL device source, release v2.27.7-1.
\href{https://github.com/NVIDIA/nccl/blob/593de54e52679b51428571c13271e2ea9f91b1b1/src/device/prims_ll.h}{LL primitives},
\href{https://docs.nvidia.com/deeplearning/nccl/user-guide/docs/usage/collectives.html}{collective operations guide},
and \href{https://github.com/NVIDIA/nccl/blob/593de54e52679b51428571c13271e2ea9f91b1b1/src/device/all_reduce.h}{all-reduce specialization}.
Revision \texttt{593de54e5267}.

\bibitem{ref6}
NVIDIA. CUDA Runtime API 12.8: Event Management.
\href{https://docs.nvidia.com/cuda/archive/12.8.0/cuda-runtime-api/group__CUDART__EVENT.html}{Event record and wait semantics}.
\end{thebibliography}
\end{document}